%% file: main.tex
\documentclass[letterpaper]{article}
\usepackage{prepr}
\input{_format}
\usepackage{tabularx}
\usepackage{booktabs}
\title{Getting It Done or Learning to Do It?\\ How Programming Students Navigate Generative AI}

\author{
\PREPauthor{Michael Vierhauser}{University of Innsbruck, Department of Computer Science}{Michael.Vierhauser@uibk.ac.at}
\PREPauthor{Iris Groher}{Johannes Kepler University Linz, Institute of Business Informatics -- Software Engineering}{iris.groher@jku.at}
\PREPauthor{Gordon Fraser}{University of Passau}{gordon.fraser@uni-passau.de}
}

\setvenue{\textbf{49th Int'l Conference on Software Engineering - ICSE SEET}}
\setvenueone{the \textbf{49th Int'l Conference on Software Engineering - \newline Software Engineering Education and Training Track (ICSE SEET)}}
\setyear{2027}
\setdoi{n/a}

\hypersetup{
  pdftitle={Getting It Done or Learning to Do It? How Programming Students Navigate Generative AI},
  pdfauthor={Michael Vierhauser, Iris Groher, Gordon Fraser},
  pdfsubject={Preprint -- accepted at ICSE SEET 2027},
  pdfkeywords={Computer Science Education, AI-Supported Learning, Programming Education}
}

\begin{document}
\pagestyle{custom}
\maketitle

\input{sec_00_abstract}


\input{sec_01_introduction}
\input{sec_02_stateoftheart_v2}

\input{sec_03_methodology}
\input{sec_04_results}
\input{sec_05_discussion}
\input{sec_06_threats}
 \input{sec_07_conclusion}

\clearpage
\balance

\bibliographystyle{abbrvurl}
\bibliography{references}

\end{document}

%% file: _format.tex
\usepackage{amsmath,amsfonts} 
\usepackage{url}
\usepackage{booktabs} 
\usepackage{graphicx}
\usepackage{textcomp}
\usepackage{xcolor}
\usepackage{xspace}
\usepackage{hyperref}
\usepackage{balance}
\usepackage{colortbl}
\usepackage{tabularx}
\usepackage{tabulary}
\usepackage{booktabs}
\usepackage{multicol}
\usepackage{multirow}
\usepackage{rotating}
\usepackage{caption}
\usepackage{subcaption}
\usepackage[export]{adjustbox}
\usepackage{tabularx}
\usepackage{tikz}
\usepackage{float}
\usepackage[shortlabels]{enumitem}
\usepackage[most]{tcolorbox}
\usepackage{xparse}
\usepackage{etoolbox}
\usepackage{xurl}

\definecolor{commentGreen}{RGB}{128,127,41}
\definecolor{stringGreen}{RGB}{0,127,38}
\definecolor{keywordRed}{RGB}{151,0,11}
\definecolor{typePurple}{RGB}{128,3,82}
\definecolor{variableBlue}{RGB}{0,0,255}
\definecolor{annotationRed}{RGB}{198,4,38}
\definecolor{annotationBlue}{RGB}{32,21,223}

\definecolor{01gen}{RGB}{245,245,245}
\definecolor{02los}{RGB}{213,232,212}
\definecolor{03act}{RGB}{225,213,231}
\definecolor{04ref}{RGB}{218,232,252}
\definecolor{05misc}{RGB}{255,242,204}

\newcommand{\citeetal}[1]{\emph{et~al.}~\cite{#1}\xspace}
\newcommand{\cid}[1]{[\emph{#1}]}

\newenvironment{keywords}[1]
{
  \par\noindent\textbf{Keywords: }%
  \@keywords#1,\@nil
  \par
}{}

\def\@keywords#1,#2\@nil{%
  #1%
  \if\relax\detokenize{#2}\relax
  \else
    ~\textbullet~%
    \@keywords#2\@nil
  \fi
}

\newtcolorbox[auto counter]{reqbox}[1]{title={\bfseries #1},
  coltitle=white, 
  leftrule=0.25mm,
  rightrule=0.25mm,
  bottomrule=0.25mm,
  toprule=0.25mm,
  colframe=white!45!black, boxsep=2pt,left=4pt,right=4pt,top=3pt,bottom=3pt,  sharpish corners}

  \definecolor{recframe}{HTML}{1F6F78}
\newcommand{\rectagline}[1]{%
  \if\relax\detokenize{#1}\relax\else
    {\centering\itshape\color{recframe!80!black}#1\par}%
    \vspace{2pt}{\color{recframe!35!white}\hrule height 0.4pt}\vspace{3pt}%
  \fi}
\newtcolorbox[auto counter]{recbox}[2][]{title={\bfseries Recommendations: #2},
  drop shadow={black!01!white},
  coltitle=white,
  colframe=recframe,
  colback=recframe!6!white,
  leftrule=1.2mm,
  rightrule=0.25mm,
  bottomrule=0.25mm,
  toprule=0.25mm,
  boxsep=2pt,left=4pt,right=4pt,top=3pt,bottom=3pt,
  parbox=false,
  before upper={\setlength{\parindent}{0pt}\setlength{\parskip}{3pt}\small\rectagline{#1}},
  sharpish corners}

%% file: sec_00_abstract.tex
\begin{abstract}
Generative AI (GenAI) can help software engineering and programming students understand difficult concepts, obtain feedback, and overcome obstacles in coursework. The same tools can also supply solutions that let students bypass the reasoning and practice an assignment is intended to develop. Educators therefore face a design problem: how can courses support useful AI assistance while preserving opportunities to develop and demonstrate independent understanding? 
We conducted a mixed-methods survey among Computer Science and Business Informatics students at two universities, combining descriptive analysis of 96 completed responses with inductive coding of 159 free-text answers from 66 students. Students report frequent GenAI use alongside much less frequent instructor encouragement: 86\% use GenAI at least several times a week, but only 12\% are encouraged by instructors to do so this often. Most perceive GenAI as both a learning aid and a risk to their learning progress. They value it as an always-available tutor, but also describe completing assignments without developing independent understanding, some report recognizing these gaps during exams. Many set their own rules for AI use that can be difficult to maintain under workload and peer pressure. 
Further issues concern the quality of AI output and AI-generated teaching material, lost human interaction, and unequal access to paid tools. 
Based on these findings, we derived seven recommendations, including making expectations about AI use explicit, assessing individual understanding, and preserving meaningful practice and human interaction.
\end{abstract}

%% file: sec_01_introduction.tex
\section{Introduction}
\label{sec:intro}
Since the public release of ChatGPT in late 2022, generative AI (GenAI) tools based on large language models (LLMs) have become common study tools  used to write, review, test, debug, and reason about code~\cite{kasneci2023chatgpt,prather2025beyond,keuning2024courses}. Within a few semesters, AI-powered code completion, chat-based assistants, and increasingly autonomous coding agents have become part of the everyday workflows of programming and software engineering (SE) students, often before instructors could decide whether, how, and for which tasks their use should be allowed~\cite{prather2025beyond}. Research in programming and SE education has responded by investigating how AI-related skills such as prompt engineering, code review, or judging AI output should be taught~\cite{denny2024prompt,vadaparty2024cs1}, how AI can be integrated into individual courses and curricula~\cite{luciano2025,vierhauser2024towards,groher2026blueprints}, and how it can support teaching itself~\cite{liffiton2023codehelp,Kazemitabaar2024,bassner2024iris}. 

At the same time, GenAI threatens two key purposes that coursework in programming and SE serves -- giving students the opportunity to practice, and allowing them to demonstrate what they have learned. Students can obtain explanations and convincing solutions without working through the problem themselves, and several studies show that GenAI can improve the performance of a student on exercises without improving their learning~\cite{bassner2026dissociation}; in some cases, it even harms it~\cite{bastani2025guardrails,prather2024widening}. On the other hand, AI assistance can help students overcome challenges such as debugging unfamiliar code or understanding larger systems and engage with difficult material~\cite{bassner2026dissociation,hou2024helpseeking}. Educators therefore face a design problem: how can courses support useful AI assistance while preserving opportunities to develop and demonstrate independent understanding?

However, most evidence on GenAI in teaching originates from evaluations of individual interventions or  courses~\cite{luciano2025,bassner2024iris,groher2026design}. Surveys on students' GenAI use~\cite{vongarrel2023ai,Balabdaoui_2024,hirabayashi2024harvard,yabaku2024,keuning2024courses} mostly report how often and for which tasks students use these tools, or their general attitudes toward them. Recent studies have begun to investigate challenges and ethical concerns~\cite{qin2026role}, awareness of institutional rules~\cite{bischof2026knowing}, and the pressures that lead students to use AI against their own judgment~\cite{fu2026everyone}. 
Still, comparatively little is known about how programming and SE students deal with the trade-off between getting coursework done and learning from it, in which situations they prioritize task completion, what makes them give up their own rules, and to what extent their courses and institutions support them in doing so.

If students are left to deal with this trade-off largely on their own, they may become over-reliant on GenAI without acquiring the programming and SE skills, understanding, and background knowledge needed to judge its output. In contrast, students in courses that simply ban GenAI miss the chance to learn how to use it responsibly, a skill increasingly expected in professional work~\cite{Savolainen_2026}. Assignments and assessments need to be \emph{designed for} a setting in which GenAI is available, rather than adapted course by course once it is already in use. Understanding \emph{how} students currently use these tools, and how they perceive the resulting benefits and risks, is therefore a vital starting point for such a redesign.

We investigate these practices through a survey of students in Computer Science (CS) and Business Informatics (BI) programs at two universities structured around three research questions:

\begin{itemize}[leftmargin=0pt, itemindent=0pt, labelwidth=0pt, labelsep=0pt]
  \item[] \textbf{RQ1---Adoption \& Integration:} How frequently, and for which tasks, do students use GenAI tools in their studies, to what extent do instructors encourage this, and how do students think GenAI should be integrated into their courses?
  \item[] \textbf{RQ2---Perceived Impact:} How do students perceive the
    impact of GenAI on their learning, understanding, and engagement with problem solving?
  \item[] \textbf{RQ3---Usage Practices \& Policy Awareness:} How do students handle AI-generated output and their own reliance on it, and how aware are they of institutional policies?
\end{itemize}

We answer these questions with a mixed-methods analysis of 96  complete survey responses and inductive open coding of 159 free-text answers by three researchers. 
Our results show that GenAI use is largely self-directed: 86\% use GenAI at least several times a week, but only 12\% are encouraged by instructors to do so this often. Students perceive GenAI as both a learning aid and a risk to their learning, often at the same time. Many set their own rules for responsible use, but report relaxing them under workload, peer expectations, and harder tasks. Although most report checking or rewriting AI output, some describe gaps in their understanding that they often only notice in exams. Our analysis further reveals concerns about the quality of both AI output and AI-generated teaching material, the loss of human interaction, and unequal access to paid tools.

In summary, this paper makes the following contributions:
\begin{itemize}[leftmargin=*]
  \item An empirical analysis of how students adopt GenAI, how they perceive its impact on their learning, how they handle its output, and how aware they are of institutional policies.
  \item A categorization of how students experience the trade-off between getting coursework done and learning, ranging from effects on learning and social interaction to perceived pressure and personal rules for AI use.
  \item Seven recommendations (R1--R7) for courses, assessment, and curriculum design, addressing what and how we teach, and how we assess whether students have learned it.
\end{itemize}

The remainder of the paper is structured as follows. \citesec{background} discusses background and related work. \citesec{method} describes our survey and analysis method. \citesec{results} reports on the  results for our three research questions. In~\citesec{discussion}, we discuss five emerging themes, each with recommendations for teaching practice. Finally, \citesec{threats} addresses threats to validity, and we conclude the paper in \citesec{conclusion}.

%% file: sec_02_stateoftheart_v2.tex
\section{Background, Motivation, and Related Work}
\label{sec:background}

Course and assessment design must account for the possibility that AI helps students produce a solution without developing the understanding needed to produce or evaluate it independently.
Research on learning outcomes and students' experiences provides a basis for judging how teaching tools and institutional policies can support learning alongside task completion.
 
Early position papers recognized that LLMs would change how students learn and how programming is taught, offering opportunities such as personalized explanations and feedback while raising concerns about over-reliance and academic integrity~\cite{kasneci2023chatgpt,becker2023programming,denny2024computing}.
Initial reactions among programming instructors were divided, ranging from banning the tools to embracing them~\cite{lau2023ban}. Since then, the community has increasingly argued that banning is impractical and futile, and that educators should instead actively integrate these tools into teaching~\cite{prather2023robots,choudhuri2025frontline}.
A recent review of research, teaching practices, and tools documents how fast this field has grown~\cite{prather2025beyond}. At the same time, GenAI has become common in professional work~\cite{Savolainen_2026}, which makes learning to use it responsibly part of preparing students for their careers.

\subsection{Observed Performance–Learning Trade-off}
The integration of GenAI is complicated by the fact that completing a task with AI and learning from it is not the same. Several studies suggest that GenAI can improve short-term performance while harming learning. Prather~\citeetal{prather2024widening} found that GenAI helped novices who were already doing well to work faster, but made things worse for those who were struggling, leaving them with an illusion of competence.
In a randomized controlled trial with 275 programming students, Bassner~\citeetal{bassner2026dissociation} found that both a tutor with guardrails and unrestricted ChatGPT raised exercise scores, but neither improved conceptual understanding compared to a control group without AI.
In an experiment with nearly 1,000 high-school students, Bastani~\citeetal{bastani2025guardrails} found that unrestricted access to GPT-4 improved practice performance but led to worse exam results once access was removed, an effect largely avoided by a tutor with guardrails.

\subsection{Course-Level Responses}
Instead of leaving students to general-purpose chatbots, several courses have integrated GenAI directly into their teaching. CS1-LLM redesigned an introductory programming course around LLM-assisted programming~\cite{vadaparty2024cs1}. Several other approaches created course-specific assistants with pedagogical guardrails that guide students rather than hand out solutions: CodeHelp~\cite{liffiton2023codehelp} and CodeAid~\cite{Kazemitabaar2024} were deployed in programming classes, and Iris, integrated into the Artemis learning platform, uses the task description, the student's code, and automated feedback to provide context-aware hints~\cite{bassner2024iris}. Groher~\citeetal{groher2026design} deployed a course-aware tutor based on retrieval from course material in an introductory Python course and observed that students used it mainly for conceptual understanding, implementation guidance, and debugging.
These tools can be seen as an attempt to alleviate the trade-off between performance and learning by design, although guardrails alone do not guarantee learning gains~\cite{bassner2026dissociation}. Moreover, adaptations typically happen course by course. From the students' perspective, this results in a gap between their self-directed use and its consistent integration into courses (cf.~\citesec{discussion}).

\subsection{Institutional Responses: Policies and Assessment}
Institutions have responded to GenAI mainly through assessment guidelines and academic integrity rules. In 2023, fewer than half of the world's top 50 universities had published guidelines on GenAI in assessment~\cite{moorhouse2023guidelines}. Frameworks such as UCL's three categories of GenAI use in assessment~\cite{ucl2023categories}, the AI Assessment Scale~\cite{perkins2024artificial,perkins2025reimagining}, and traffic-light schemes~\cite{vaidhiyanathan2026} help instructors to describe which kind of AI use is permitted. For programming, the ACM task force on GenAI and programming assessment has published recommendations for
educators~\cite{gordon2026taskforce}. Whether such rules reach students largely differs. In a survey of Business Information Systems and E-Government students, only about a quarter were aware of their institution's GenAI regulations~\cite{bischof2026knowing}. In contrast, 70\% of the SE students surveyed by Qin~\citeetal{qin2026role} reported that their instructors had communicated which uses were acceptable.

\subsection{Students' Perspectives}
Several surveys show that students adopted GenAI quickly and broadly~\cite{vongarrel2023ai,Balabdaoui_2024}. Studies in programming and SE education mostly report how often and for which tasks students use these tools, in which courses they consider it acceptable~\cite{keuning2024courses}, and which tools they prefer~\cite{yabaku2024}.

Hou~\citeetal{hou2024helpseeking} found that students were adopting GenAI quickly as a help resource and observed early signs that using it effectively is a skill that benefits some students more than others. Baresi~\citeetal{luciano2025} introduced ChatGPT in five SE courses at four universities and found it was perceived as more useful for low-level activities such as coding and debugging than for analysis and design.
Choudhuri~\citeetal{choudhuri2024far} found in a controlled study that ChatGPT did not increase productivity or self-efficacy of students but did increase frustration, and their follow-up interview study~\cite{choudhuri2025frontline} traced students' challenges back to faults and gaps in the tools themselves.

Other studies point to side effects of this adoption: computing students increasingly redirect each other's questions to ChatGPT instead of helping one another and report feeling more isolated~\cite{hou2025roads}, and at Harvard, about 30\% of students who use GenAI pay for premium subscriptions~\cite{hirabayashi2024harvard}.

Two recent studies investigate similar questions as our work. Qin~\citeetal{qin2026role} surveyed 130 undergraduate students in upper-level SE courses at two universities, building on the usage and challenge framework of Choudhuri~\citeetal{choudhuri2025frontline}. 
They found that students most often used GenAI to deepen their understanding of concepts they had already partly mastered and to improve existing code. They reported hallucinations and missing rationales as recurring problems, raised concerns about fairness and misconduct, and asked for clearer guidance from instructors, a pattern we also observe in our own results (cf.\ \citesec{results}).
In a smaller study, Fu~\citeetal{fu2026everyone} interviewed 23 college students across disciplines and found that students develop personal rules for their AI use, but that deadlines and grading push them to use AI even when they believe it harms their learning. Peer groups establish their own AI norms regardless of official policies, which students perceive as generic and inconsistent.

While we share some findings with both studies, our work also differs from each. Unlike Qin \emph{et al.}, we derive students' perceptions from their own descriptions using inductive coding, rather than from a predefined framework, and we cover students across courses rather than within specific SE courses.
Compared to Fu \emph{et al.}, we focus on programming students, combine survey data with coded free-text answers, and connect the circumstances in which students prioritize task completion over learning to concrete implications for course and curriculum design.  Building on these findings, we derived seven concrete recommendations for course, assessment, and curriculum design.

%% file: sec_03_methodology.tex
\section{Methodology}
\label{sec:method}

To answer our three RQs and gain deeper insights into the current usage of GenAI tools in programming courses, we conducted an online survey among CS and BI students at two institutions during the summer term of 2026 (between March and July).
The goal was to capture (i) how students currently use GenAI tools in the context of their studies, (ii) how they perceive the resulting benefits and risks, and (iii) how aware they are of institutional policies governing such use. 
We analyzed the questions quantitatively and performed qualitative coding for the open-ended questions (cf.~\citefig{method}).

\subsection{Study Context and Recruitment}

We distributed the survey to CS and BI students at our two universities during the 2026 summer term, and responses were collected between March 1 and July 7, 2026. We announced the survey in three introductory programming courses at both universities (with approx. 100-150 students each) and via the study programs' mailing lists.

The authors teach programming and software engineering courses at both universities, including the courses in which the survey was announced. 
In these courses, GenAI had not yet been integrated systematically. We allowed or encouraged its use only occasionally, for individual tasks where we considered it appropriate.

At the start of the survey, participants were informed about the purpose of the study and how their data would be used, and gave their informed consent. To avoid pressure on students, participation was voluntary and anonymous, had no effect on grades, and was not compensated.  Based on the institutional guidelines, the study did not require formal review by an ethics board, as no sensitive student data was collected.

\subsection{Survey Design and Setup}

We distributed the survey to students using a LimeSurvey instance hosted at one of the universities. The survey comprised a combination of basic demographic questions (gender, study program, and semester), questions on tools and their usage frequency, the tasks/activities they are used for, access and payment, perceived impact, reliance/verification practices, and policy awareness. 

More specifically, it was structured in six parts:
\begin{enumerate}[leftmargin=*]
    \item How frequently students use GenAI tools for their studies, and how frequently instructors encourage such use.
    \item Which tools students use and for which tasks.
    \item Whether and how students pay for access to these tools.
    \item How students handle AI-generated output, e.g., whether they always
validate or rewrite it, or simply use it as is.
    \item Whether students are aware of institutional policies on GenAI use.
    \item Six statements (three positive, three negative) on the perceived impact of GenAI on learning, rated from \emph{strongly disagree} to \emph{strongly agree}.
\end{enumerate}

We used a combination of multiple-choice questions and a 5-point Likert scale. 
The questionnaire was designed by two of the authors and reviewed by an external educator, who was not involved in the study, for clarity and completeness, and we revised the wording based on this feedback.

\begin{figure*}[t!]
  \centering
 
  \includegraphics[width=0.919\linewidth]{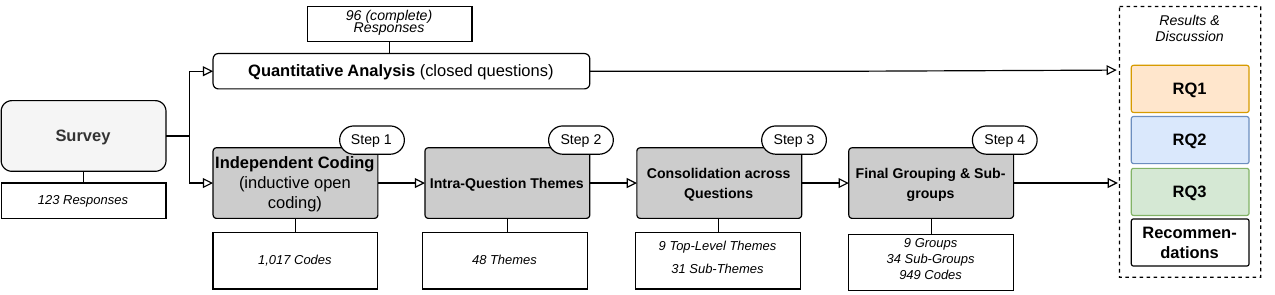}
  \caption{Research method: quantitative analysis of the closed questions and four-step qualitative coding of the free-text answers.}
   \label{fig:method}
   \vspace{-1em}
\end{figure*}

Additionally, we added three open-ended free-text questions on experienced risks/benefits, preferences for active (encouraged by the lecturer) GenAI use in courses and assignments, and changes in study habits.

\begin{itemize}[leftmargin=*]
  \item {OQ1 -- ``What risks/benefits have you personally experienced when using generative AI tools in the context of your courses/study?''}
  \item {OQ2 -- ``How do you feel about course assignments that allow or encourage the use of generative AI tools?''}
  \item {OQ3 -- ``How would you say has AI and the availability of generative AI tools changed your study habits? (Both positive and negative)''}
\end{itemize}

The closed-ended questions mainly address RQ1 (usage frequency, tools, tasks, and instructor encouragement) and RQ3 (usage practices and policy awareness). The Likert statements and the open-ended questions (OQ1--OQ3) mainly address RQ2.

The full survey is part of our supplemental material.

\subsection{Responses and Participant Characteristics}

In total, we received 123 responses, of which 96 completed the entire survey. 
The remaining 27 students stopped early (22 of them within the first few pages). We therefore based the quantitative analysis on the 96 complete responses. 
For the qualitative analysis, we used all free-text answers. This resulted in a total of 159 free-text responses from 66 students (52 for OQ1, 55 for OQ2, and 52 for OQ3).

Of the 96 students who completed the survey, 87\% were enrolled in bachelor's programs, namely Computer Science (50\%), Business Informatics (27\%), and Artificial Intelligence or Data Science (10\%). The remaining 13\% were enrolled in master's programs.
Most students were in their first  (42\%) or second year (34\%) of study, and 21\% were in their fifth semester or above, and 3\% did not answer. Our sample therefore mainly reflects students in the early and middle phases of their bachelor's studies. Of the respondents, 78\% identified as male, 15\% as female, and 2\% as diverse or other; 5\% preferred not to answer.

\subsection{Data Analysis}
\label{sec:analysis}

\textbf{Quantitative Analysis:} For the closed-ended questions, we computed descriptive statistics. We used Claude Code to create a Python script for statistics and visualization, verified its output against the raw data, and interpreted the results manually. We analyzed the free-text answers using inductive open coding~\cite{seaman1999qualitative}, followed by several rounds of consensus-based grouping with three researchers.

 A single answer could describe several experiences, and related experiences could recur across questions.
The coding process needed to retain these distinctions while consolidating related accounts.

\emph{Step 1 -- Independent open coding.}
In the first step, all three researchers independently coded all 159 answers. Each assigned one or more short, descriptive codes per answer, without a predefined codebook. OQ3 explicitly asked for both positive and negative changes, so each coder recorded positive and negative codes separately. This resulted in four coding parts: OQ1, OQ2, OQ3-pos, and OQ3-neg. In total, the three coders assigned 1,017 codes.

\emph{Step 2 -- Initial intra-question themes.}
Since each coder performed the coding independently, the resulting codes
used their own wording, and codes with the same/similar meaning often had different labels (e.g., \emph{``hallucinations''} vs. \emph{``AI generates wrong information''}). 
To facilitate the subsequent manual consolidation and discussion, we used a Python script that, per coding unit, grouped near-identical codes, i.e., codes with a high similarity capturing typos and inflections (such as ``hallucination/hallucinations''). The script, however, ignores negation, e.g., ``learning'' and ``not learning'' or ``increased efficiency'' and ``reduced efficiency'' may end up in the same group. We therefore treated its output only as suggestions, all groupings were manually checked, and when necessary rejected by the researchers.

Based on this, the three researchers then jointly sorted all candidate groups into themes, separately for each question. During multiple rounds of discussion, both online and offline, they split groups that combined unrelated codes and moved codes that had been grouped incorrectly. 
This step resulted in 48 question-specific themes (OQ1: 7, OQ2: 17, OQ3-pos: 16, OQ3-neg: 8).

\emph{Step 3 -- Consolidation across questions.}
During the initial grouping, it became obvious that many themes reappeared and were shared across questions (e.g., ``reduced understanding'' in both OQ1 and OQ3-neg).
To obtain a complete picture of the data, we merged the themes across all four coding units instead of reporting them separately.
We first merged themes with similar meaning. All three researchers then reviewed the resulting groups and moved or split individual groups whose meaning did not fit the rest of their group. In unclear cases, we checked each decision against the original answers and discussed it again among all three researchers.
As part of this, we also excluded codes that were too vague or too general (e.g., \emph{``positive''}, \emph{``don't use it''}, \emph{``easier''}).  This resulted in 9 top-level themes with 31 sub-themes.

\emph{Step 4 -- Final groups and sub-groups.}
In a final round, we revisited the sub-themes within each (splitting or adding sub-groups where codes did not fit), and, after discussion among all researchers, moved any remaining misplaced codes. This resulted in a final set of 9 groups and 34 sub-groups, covering 152 answers and 949 codes. The remaining 68 codes, and their underlying statements, expressed only an overall stance (e.g., ``positive'') or were too vague to interpret.

For each sub-group, Figures~\ref{fig:groups-1},~\ref{fig:groups-2}, and~\ref{fig:groups-3} report the number of answers containing at least one of its codes. An answer can belong to several sub-groups, group counts are not the sum of the sub-group counts. Since we used free-form codes rather than a shared codebook, we did not compute inter-rater reliability. Following McDonald~\citeetal{maci2019}, we resolved disagreements through discussion and consensus in all steps, as is common practice for inductive coding.

When quoting students, we label each quote with its ID: RB-xxx for OQ1 (risks/benefits), AS-xxx for OQ2 (AI-encouraged assignments), and ST-xxx for OQ3 (study habits). IDs refer to individual answers, which can also be found in our supplementary material.

%% file: sec_04_results.tex
\section{Results}
\label{sec:results}

\subsection{Adoption and Encouragement (RQ1)}
RQ1 focuses on how students adopt GenAI and how far their courses integrate it. 
Overall, the results show that GenAI is a regular part of students' studies,
but one that largely happens on their own initiative rather than as an intended
part of their courses.

\bullitem{Usage and Encouragement}
Based on the responses, we can conclude that GenAI tools are part of most students' everyday study and learning activities. Overall, 86\% of the students use GenAI at least several times a week, almost half (46\%) even daily, while only 4\% never use it.

This contrasts sharply with how often instructors encourage GenAI use. Only 12\% of the students report that an instructor encourages GenAI use or makes it part of an assignment at least several times a week, while for 55\% this happens less than once a month or never.
Among the students who use GenAI at least several times a week, more than half (46 of 83) are rarely or never encouraged to do so. Thus, much of the GenAI use currently appears to happen on students' own initiative rather than as an intended part of their courses.\vspace{0.45em}

\input{figures/groups/group_figure_1}

\begin{figure*}[t]
  \centering
  \begin{subfigure}[b]{0.48\textwidth}
    \centering
    \includegraphics[width=\linewidth]{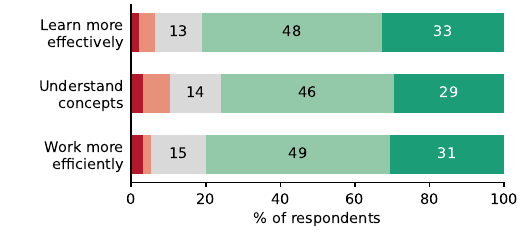}
   \caption{Positive: AI helps me learn more effectively, understand difficult concepts better than existing course material, complete
      tasks more efficiently.\phantom{xxxxxxxxxxxxxx}}
    \label{fig:likert:positive}
  \end{subfigure}
  \hfill
  \begin{subfigure}[b]{0.47\textwidth}
    \centering
    \includegraphics[width=\linewidth]{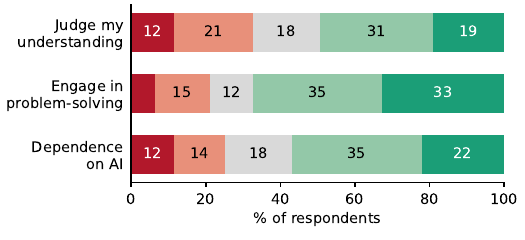}
     \caption{Negative: AI makes it harder to judge my level of understanding, prevents me from fully engaging with the problem-solving process, and makes me more dependent.}
    \label{fig:im-neg}
  \end{subfigure}
  \caption{Students' agreement with the perceived impact statements (N=95, values in \%). Bars range from strongly disagree (dark red) and disagree  (light red),  neither agree nor disagree (grey), to agree (light green)  and strongly agree (dark green). Labels abbreviate the statements.}
  \label{fig:im-pos}
  \vspace{-0.7em}
\end{figure*}

\bullitem{Tasks and Tools}
Based on the responses, students mostly use GenAI to generate explanations of tasks, assignments, or code (89\%) and to prepare for exams (81\%), followed by programming (57\%), writing (50\%), and generating solutions for non-code exercises (45\%) (multiple answers were possible).

Regarding tools, general-purpose tools/chat applications dominate. Over 90\% use at least one of them (ChatGPT -- 80\%, Gemini -- 67\%, or Claude -- 34\%). Only about a third of the students reported using an IDE-integrated assistant such as GitHub Copilot.

Access to paid tools is mostly self-organized: 45\% only use free versions, 34\% pay for subscriptions themselves, and 29\% use student packages, while only 8\% receive paid access from their university (multiple answers were possible).

 The free-text answers related to RQ1, mostly from the question on AI-encouraged assignments (OQ2), fall into three groups (G1--G3, \citefig{groups-1}).\vspace{0.45em} 

\bullitem{G1 -- Future Work and Inevitability of AI}
When asked about AI-encouraged assignments, the most common argument for integrating AI into courses refers to their future anticipated work (\emph{Future Work \& Employability}).
One key argument is that \emph{``this [AI] is the future of how work will be done, so we need to adapt and encourage it and not treat it as a threat but as a 100x productivity tool''}~\cid{AS-052} and that banning AI is pointless anyway. Alongside learning benefits, this future-work argument is one of the main justifications students give for using GenAI in courses. What students perceive as inevitable for their future jobs, however, quickly becomes something they feel they cannot opt out of today.\vspace{0.45em}

\bullitem{G2 -- Pressure using AI}
Several students describe exactly this: \emph{``Sometimes you feel forced to use AI and lean into it because it's supposed to be the future and it should save you time''}~\cid{AS-036}. Since instructors rarely encourage AI use explicitly, this pressure does not stem from course requirements, but from the conditions under which students study.
The most common one is \emph{time and workload pressure}. Students report that with deadlines from several courses at once, using AI becomes the only way to keep up, even when they would prefer to work through a task themselves: \emph{``[...] so that I do not have the time or motivation to really learn something and just want to finish it''}~\cid{ST-025}. Students also report an \emph{expectation to use AI}. They feel that others, in particular their peers, use AI and that not doing so puts them at a disadvantage as mentioned by one student that \emph{``it makes it
impossible for people that don't use generative AI Tools''}~\cid{AS-044}.
Finally, some students perceive that \emph{``it's [use of GenAI] implicitly necessary because homeworks get harder and harder because everyone expects you to use AI anyway''}~\cid{AS-055}. In this case, the pressure comes from courses, but implicitly, through the difficulty of the tasks rather than through explicit instructions.\vspace{0.45em}

\bullitem{G3 -- Course/Curriculum Design and Teaching Strategies}
Given that students see AI as unavoidable, clear decisions need to be made on where and how it belongs in their studies, rather than simply allowing or banning it. 
Introductory courses are seen as the place to build foundations without AI, while advanced courses should actively encourage it. But students also did recognize that it should be used \emph{``as a tool [...] rather than replacing their own brains''}~\cid{AS-013}. Students also distinguish between types of work: AI is more appreciated in individual projects, whereas several students describe group work in which AI was allowed as frustrating.

\begin{reqbox}{\small RQ1: GenAI Adoption}{}
GenAI is part of students' everyday studies: 86\% use it at least several times a week, yet only 12\% are encouraged by instructors to do so this often.
Adoption is thus largely self-directed. Many students support integrating AI into courses, mainly because of its role in future work (G1), but also describe an implicit pressure to use it (G2) and ask for level-dependent integration and meaningful AI assignments~(G3).
\end{reqbox}

\subsection{Perceived Impact / Risks \& Benefits (RQ2)}
Overall, students rate the benefits of GenAI quite positively. 81\% agree that AI helps them learn more effectively (mean 4.05 on a five-point scale, \citefig{im-pos}), 80\% that it helps them complete tasks more efficiently (4.02), and 75\% that it helps them understand difficult concepts better than the existing course material (3.92).
At the same time, many students also report negative effects  (\citefig{im-neg}). 68\% agree that AI sometimes prevents them from fully engaging with the problem-solving process (3.73), and 57\% that it makes them more dependent and reduces active learning (3.42). Whether AI makes it harder to judge their own level of understanding is the most contested statement (50\% agree, 33\% disagree; 3.24). 
For RQ2, the free-text answers form five groups (G4--G8; \citefig{groups-2} and \citefig{groups-3}).\vspace{0.45em}

\bullitem{G4 -- Negative Impact on Learning \& Effort}
The largest group, covering about half of the coded answers, describe negative effects on learning, addressing how much, or how deeply, they learn. Interestingly, students do not necessarily  ``blame'' GenAI itself for this, but instead describe how it lets them skip the parts of learning that require effort, i.e., the phase of struggling with a problem that would otherwise lead to understanding: \emph{``I don't spend much time struggling, instead I have the problem solved by AI. [...] but this also reduced my ability to figure out concepts by myself''}~\cid{ST-043}.
Several answers also show that students underestimate the resulting  knowledge gap and only realize too late --- during exams when AI is no longer available -- that they do not fully understand the course material. \emph{``Better results in the assignments, even if I do not fully understand the concepts. Which then results also in worse results on exams''}~\cid{ST-045}.\vspace{0.45em}

\input{figures/groups/group_figure_2}

\bullitem{G5 -- Quality of Responses and AI Output}
Students seem to be well aware of potential errors and somewhat take them for granted. What concerns more than just wrong outputs is the fact that errors are not immediately visible, or they are not able to assess whether an output is correct or not. 
AI \emph{``completely makes up solutions but presents it as valid''} \cid{RB-009}. Students also noticed that AI tends to agree with them, \emph{``always telling them `You're right' or `That's exactly it!'\,''}~\cid{ST-022}, which one student referred to as manipulative.
This tendency of LLMs to be overly positive and telling users what they want to hear, is known as sycophancy, and subject to active research~\cite{wang2026truth,sharma2024towards, fanous2025syceval}. Work in educational settings suggests that it can reinforce misconceptions instead of correcting them~\cite{arvin2025check}.
This can also impact the learning success of students: \emph{``[..] didn't recheck it which caused me to submit incorrect stuff''}~\cid{RB-051}.

Beyond the often reported hallucinations, students also describe output that is correct but does not fit their needs and  notice clear differences between models, which links the quality they experience to the tools they can afford. (cf.~\citesec{discussion} -- Equity of Access).

\bullitem{G6 -- Efficiency and Benefits}
Efficiency is the benefit students mentioned most frequently. AI \emph{``made me get things done way faster than before''}~\cid{ST-050}, for example, automating routine tasks such as writing boilerplate code. This also extends to  improved and faster understanding. This perception, however, is somewhat divided. Several other students reported reduced learning (G4), suggesting that what feels like faster understanding does not necessarily result in lasting learning outcomes.
Finally, students mentioned the easy availability of GenAI, also for questions students would not ask a person (e.g. another student or instructor). This comes with a downside that we  discuss further in~\citesec{discussion} -- Social Interactions.

\bullitem{G7 -- Using AI for Learning}
While the previous group (G6)  mainly covers aspects of ``getting things done'', G7 describes AI as part of the learning process itself and specific tasks/activities students use it for.
The most frequently mentioned use is explanation, often to fill
gaps that students perceive in their course material -- \emph{``to provide me with a better explanation of the current topic''}~\cid{RB-020}. This is also a more interactive way of exploring topics than just relying on lecture materials and students value interaction, i.e., the \emph{``opportunity to ask follow-up questions [..] ''}~\cid{ST-021}, following the idea of personalized learning, and AI as a personal tutor~\cite{liffiton2023codehelp,groher2026design}.
Furthermore, students also use AI for generating materials, and validating results and solutions.

\bullitem{G8 -- Ethics and Social Aspects}
Finally, some answers regarding potential risks concern ethical and social aspects. Most frequently among them, reduced human interaction and fewer opportunities for seeking help was mentioned -- \emph{``reduces communication between classmates as everyone starts using AI for studying''}~\cid{ST-046}.  Students also raised concerns regarding fairness and integrity, as well as environmental concerns, mentioning that these \emph{``[...] are largely unsolved''}~\cid{AS-029}, or feeling \emph{``guilty for destroying nature only because I want to keep up the pace with the world''}~\cid{RB-010}.

\begin{reqbox}{ \small RQ2: Perceived Impact}{}
Students perceive GenAI as both a learning aid and a risk, often at the same time (74\% agree with at least one positive and negative statement).
They value faster work (G6) and AI as an always-available tutor and for explanations (G7), but report reduced learning and retention, over-reliance, laziness, and loss of problem-solving skills (G4) as well as wrong or unsuitable output (G5). Furthermore, a number of social effects, e.g. fewer interactions with peers and lecturers (G8) were mentioned by the students.
\end{reqbox}

\subsection{Usage Practices and Policies (RQ3)}

Regarding usage practices, almost 90\% of the students report an awareness of potential risks and critical handling of AI-generated output. This means they either always rewrite or modify it, always check or validate it, or both. Based on the reported results, about half of all students do both, about a quarter only rewrite, and 18\% only validate the output. A further 6\% only spot-check critical output, and only 2\% use the output with minimal or no changes.

However, since these are self-reported values (of desirable/expected behavior),  they are likely subject to bias, and the actual extent of rewriting and validation is probably lower. The open-ended answers point in a similar direction, as students admit not verifying output, with direct consequences (see G5), and may be unable to assess correctness at all.

\input{figures/groups/group_figure_3}

Regarding policy awareness, the results show a rather uneven picture. 40\% report that rules are set individually per course, 21\% know that institution-wide policies exist but are not familiar with their content, 20\% do not know whether any policies exist, and only 15\% are familiar with most or all institution-wide policies.\vspace{0.45em}

\bullitem{G9 -- Rules and Responsibility}
Given this lack of clear policies and usage guidelines, many students see the responsibility for
appropriate use with themselves (\citefig{groups-3}). \emph{Self-Regulated \& Responsible Use} summarizes answers concerning personal rules and strategies against the over-reliance described in G4.

These rules do not necessarily cover \emph{whether} to use AI, but rather \emph{when} and \emph{for what}.
For example, the intention to understand a topic first and use AI only \emph{``after understanding the topic at the base level''}~\cid{RB-018}. This suggests that AI is used to explain tasks but students still try to solve the task by themselves. Interestingly, several of these rules appear not to have been there from the start, but were introduced as a reaction to a previously negative experience, such as hallucinated answers or a failed course: \emph{``When I used generative AI for homework I failed the class but when I restricted it to only explain things and I did my assignments myself I was able to get a good grade''}~\cid{ST-027}.

\begin{reqbox}{ \small RQ3: Practices \& Policies}{}
Almost all students report checking or rewriting AI output (self-reported), but only about 15\% are familiar with most or all institution-wide policies.
Lacking clear policies, students define their own rules, e.g., only using AI after understanding a topic, in several cases as a consequence of a negative experience, such as failing a class after relying on AI in assignments.
\end{reqbox}

%% file: figures/groups/group_figure_1.tex
\begin{figure}[b!]
\vspace{-0.5em}
\centering
\begingroup
\def\gfSub{\fontfamily{phv}\fontsize{6.1}{7.3}\selectfont}%
\def\gfGroup{\fontfamily{phv}\fontsize{6.4}{7.7}\selectfont\bfseries}%
\def\gfId{\fontfamily{phv}\fontsize{7.4}{8.6}\selectfont\bfseries}%
\hyphenpenalty=10000 \exhyphenpenalty=10000
\definecolor{gfaccRQ1}{HTML}{D0761E}%
\definecolor{gfaccRQ2}{HTML}{2F6CB0}%
\definecolor{gfaccRQ3}{HTML}{3C9A5A}%
\definecolor{gfink}{HTML}{1F1F1F}%
\definecolor{gfmuted}{HTML}{6B6B6B}%
\definecolor{gftrack}{HTML}{EDEDED}%
\begin{tikzpicture}[y=-1cm, gfink, line cap=butt,
  link/.style={draw=gfmuted!80, line width=0.45pt},
  txt/.style={inner sep=0pt, anchor=west}]
\node[anchor=south east, inner sep=0pt, gfmuted] at (8.75,0.21999999999999997) {\gfSub\# answers};
\fill[gfaccRQ1] (0,0.300) rectangle (0.62,1.100);
\node[inner sep=0pt, white] at (0.310,0.700) {\gfId G1};
\filldraw[fill=gfaccRQ1!10, draw=gfaccRQ1!65, line width=0.5pt] (0.7,0.300) rectangle (3.05,1.100);
\node[txt] at (0.82,0.700) {\parbox[c]{2.110cm}{\raggedright\gfGroup Future Work and Inevitability of AI}};
\draw[link] (3.05,0.700) -- (3.27,0.700);
\draw[link] (3.27,0.500) -- (3.27,0.900);
\draw[link] (3.27,0.500) -- (3.36,0.500);
\node[txt] at (3.42,0.500) {\parbox[c]{3.550cm}{\raggedright\gfSub Future Work \& Employability}};
\fill[gftrack] (7.2,0.425) rectangle (8.32,0.575);
\fill[gfaccRQ1] (7.2,0.425) rectangle (7.704,0.575);
\node[inner sep=0pt, anchor=east] at (8.75,0.500) {\gfSub 27};
\draw[link] (3.27,0.900) -- (3.36,0.900);
\node[txt] at (3.42,0.900) {\parbox[c]{3.550cm}{\raggedright\gfSub AI Is Here to Stay}};
\fill[gftrack] (7.2,0.825) rectangle (8.32,0.975);
\fill[gfaccRQ1] (7.2,0.825) rectangle (7.517,0.975);
\node[inner sep=0pt, anchor=east] at (8.75,0.900) {\gfSub 17};
\fill[gfaccRQ1] (0,1.340) rectangle (0.62,2.540);
\node[inner sep=0pt, white] at (0.310,1.940) {\gfId G2};
\filldraw[fill=gfaccRQ1!10, draw=gfaccRQ1!65, line width=0.5pt] (0.7,1.340) rectangle (3.05,2.540);
\node[txt] at (0.82,1.940) {\parbox[c]{2.110cm}{\raggedright\gfGroup Pressure using AI}};
\draw[link] (3.05,1.940) -- (3.27,1.940);
\draw[link] (3.27,1.540) -- (3.27,2.340);
\draw[link] (3.27,1.540) -- (3.36,1.540);
\node[txt] at (3.42,1.540) {\parbox[c]{3.550cm}{\raggedright\gfSub Time \& Workload Pressure}};
\fill[gftrack] (7.2,1.465) rectangle (8.32,1.615);
\fill[gfaccRQ1] (7.2,1.465) rectangle (7.387,1.615);
\node[inner sep=0pt, anchor=east] at (8.75,1.540) {\gfSub 10};
\draw[link] (3.27,1.940) -- (3.36,1.940);
\node[txt] at (3.42,1.940) {\parbox[c]{3.550cm}{\raggedright\gfSub Expectation to Use AI}};
\fill[gftrack] (7.2,1.865) rectangle (8.32,2.015);
\fill[gfaccRQ1] (7.2,1.865) rectangle (7.349,2.015);
\node[inner sep=0pt, anchor=east] at (8.75,1.940) {\gfSub 8};
\draw[link] (3.27,2.340) -- (3.36,2.340);
\node[txt] at (3.42,2.340) {\parbox[c]{3.550cm}{\raggedright\gfSub Task Getting Harder}};
\fill[gftrack] (7.2,2.265) rectangle (8.32,2.415);
\fill[gfaccRQ1] (7.2,2.265) rectangle (7.293,2.415);
\node[inner sep=0pt, anchor=east] at (8.75,2.340) {\gfSub 5};
\fill[gfaccRQ1] (0,2.780) rectangle (0.62,4.046);
\node[inner sep=0pt, white] at (0.310,3.413) {\gfId G3};
\filldraw[fill=gfaccRQ1!10, draw=gfaccRQ1!65, line width=0.5pt] (0.7,2.780) rectangle (3.05,4.046);
\node[txt] at (0.82,3.413) {\parbox[c]{2.110cm}{\raggedright\gfGroup Course/\allowbreak Curriculum Design and Teaching Strategies}};
\draw[link] (3.05,3.413) -- (3.27,3.413);
\draw[link] (3.27,3.013) -- (3.27,3.813);
\draw[link] (3.27,3.013) -- (3.36,3.013);
\node[txt] at (3.42,3.013) {\parbox[c]{3.550cm}{\raggedright\gfSub Integrating AI into Courses}};
\fill[gftrack] (7.2,2.938) rectangle (8.32,3.088);
\fill[gfaccRQ1] (7.2,2.938) rectangle (7.424,3.088);
\node[inner sep=0pt, anchor=east] at (8.75,3.013) {\gfSub 12};
\draw[link] (3.27,3.413) -- (3.36,3.413);
\node[txt] at (3.42,3.413) {\parbox[c]{3.550cm}{\raggedright\gfSub AI Literacy}};
\fill[gftrack] (7.2,3.338) rectangle (8.32,3.488);
\fill[gfaccRQ1] (7.2,3.338) rectangle (7.405,3.488);
\node[inner sep=0pt, anchor=east] at (8.75,3.413) {\gfSub 11};
\draw[link] (3.27,3.813) -- (3.36,3.813);
\node[txt] at (3.42,3.813) {\parbox[c]{3.550cm}{\raggedright\gfSub Task Design \& Learning Objectives}};
\fill[gftrack] (7.2,3.738) rectangle (8.32,3.888);
\fill[gfaccRQ1] (7.2,3.738) rectangle (7.349,3.888);
\node[inner sep=0pt, anchor=east] at (8.75,3.813) {\gfSub 8};
\end{tikzpicture}%
\endgroup
\caption{Groups and sub-groups related to RQ1 (adoption and integration). Bars show the number of free-text answers with at least one code in the sub-group.}
\label{fig:groups-1}
\end{figure}

%% file: figures/groups/group_figure_2.tex
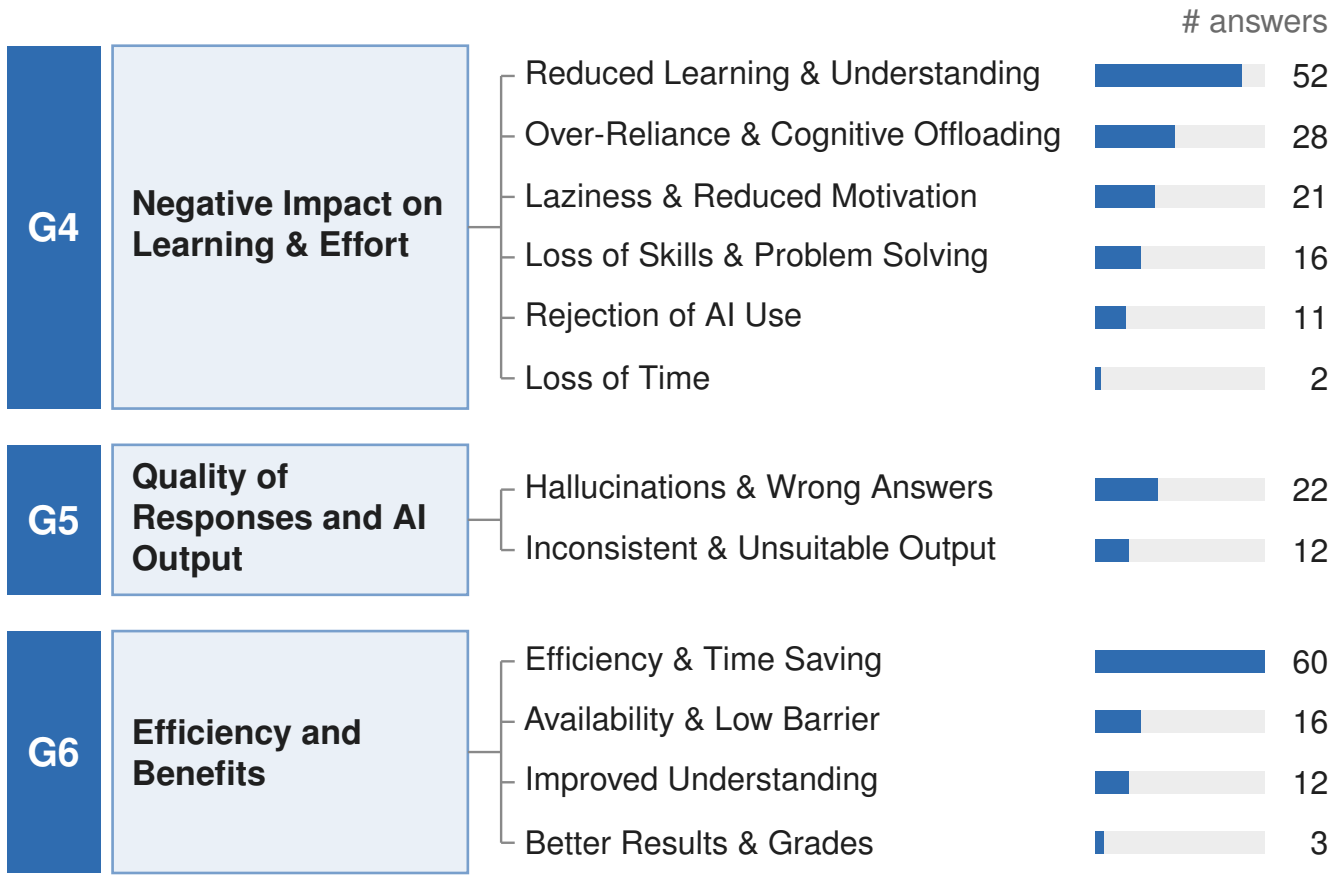
\begin{figure}[!b]
\centering
\vspace{-0.9em}
\begingroup
\def\gfSub{\fontfamily{phv}\fontsize{6.1}{7.3}\selectfont}%
\def\gfGroup{\fontfamily{phv}\fontsize{6.4}{7.7}\selectfont\bfseries}%
\def\gfId{\fontfamily{phv}\fontsize{7.4}{8.6}\selectfont\bfseries}%
\hyphenpenalty=10000 \exhyphenpenalty=10000
\definecolor{gfaccRQ1}{HTML}{D0761E}%
\definecolor{gfaccRQ2}{HTML}{2F6CB0}%
\definecolor{gfaccRQ3}{HTML}{3C9A5A}%
\definecolor{gfink}{HTML}{1F1F1F}%
\definecolor{gfmuted}{HTML}{6B6B6B}%
\definecolor{gftrack}{HTML}{EDEDED}%
\begin{tikzpicture}[y=-1cm, gfink, line cap=butt,
  link/.style={draw=gfmuted!80, line width=0.45pt},
  txt/.style={inner sep=0pt, anchor=west}]
\node[anchor=south east, inner sep=0pt, gfmuted] at (8.75,0.21999999999999997) {\gfSub\# answers};
\fill[gfaccRQ2] (0,0.300) rectangle (0.62,2.700);
\node[inner sep=0pt, white] at (0.310,1.500) {\gfId G4};
\filldraw[fill=gfaccRQ2!10, draw=gfaccRQ2!65, line width=0.5pt] (0.7,0.300) rectangle (3.05,2.700);
\node[txt] at (0.82,1.500) {\parbox[c]{2.110cm}{\raggedright\gfGroup Negative Impact on Learning \& Effort}};
\draw[link] (3.05,1.500) -- (3.27,1.500);
\draw[link] (3.27,0.500) -- (3.27,2.500);
\draw[link] (3.27,0.500) -- (3.36,0.500);
\node[txt] at (3.42,0.500) {\parbox[c]{3.550cm}{\raggedright\gfSub Reduced Learning \& Understanding}};
\fill[gftrack] (7.2,0.425) rectangle (8.32,0.575);
\fill[gfaccRQ2] (7.2,0.425) rectangle (8.171,0.575);
\node[inner sep=0pt, anchor=east] at (8.75,0.500) {\gfSub 52};
\draw[link] (3.27,0.900) -- (3.36,0.900);
\node[txt] at (3.42,0.900) {\parbox[c]{3.550cm}{\raggedright\gfSub Over-Reliance \& Cognitive Offloading}};
\fill[gftrack] (7.2,0.825) rectangle (8.32,0.975);
\fill[gfaccRQ2] (7.2,0.825) rectangle (7.723,0.975);
\node[inner sep=0pt, anchor=east] at (8.75,0.900) {\gfSub 28};
\draw[link] (3.27,1.300) -- (3.36,1.300);
\node[txt] at (3.42,1.300) {\parbox[c]{3.550cm}{\raggedright\gfSub Laziness \& Reduced Motivation}};
\fill[gftrack] (7.2,1.225) rectangle (8.32,1.375);
\fill[gfaccRQ2] (7.2,1.225) rectangle (7.592,1.375);
\node[inner sep=0pt, anchor=east] at (8.75,1.300) {\gfSub 21};
\draw[link] (3.27,1.700) -- (3.36,1.700);
\node[txt] at (3.42,1.700) {\parbox[c]{3.550cm}{\raggedright\gfSub Loss of Skills \& Problem Solving}};
\fill[gftrack] (7.2,1.625) rectangle (8.32,1.775);
\fill[gfaccRQ2] (7.2,1.625) rectangle (7.499,1.775);
\node[inner sep=0pt, anchor=east] at (8.75,1.700) {\gfSub 16};
\draw[link] (3.27,2.100) -- (3.36,2.100);
\node[txt] at (3.42,2.100) {\parbox[c]{3.550cm}{\raggedright\gfSub Rejection of AI Use}};
\fill[gftrack] (7.2,2.025) rectangle (8.32,2.175);
\fill[gfaccRQ2] (7.2,2.025) rectangle (7.405,2.175);
\node[inner sep=0pt, anchor=east] at (8.75,2.100) {\gfSub 11};
\draw[link] (3.27,2.500) -- (3.36,2.500);
\node[txt] at (3.42,2.500) {\parbox[c]{3.550cm}{\raggedright\gfSub Loss of Time}};
\fill[gftrack] (7.2,2.425) rectangle (8.32,2.575);
\fill[gfaccRQ2] (7.2,2.425) rectangle (7.237,2.575);
\node[inner sep=0pt, anchor=east] at (8.75,2.500) {\gfSub 2};
\fill[gfaccRQ2] (0,2.940) rectangle (0.62,3.932);
\node[inner sep=0pt, white] at (0.310,3.436) {\gfId G5};
\filldraw[fill=gfaccRQ2!10, draw=gfaccRQ2!65, line width=0.5pt] (0.7,2.940) rectangle (3.05,3.932);
\node[txt] at (0.82,3.436) {\parbox[c]{2.110cm}{\raggedright\gfGroup Quality of Responses and AI Output}};
\draw[link] (3.05,3.436) -- (3.27,3.436);
\draw[link] (3.27,3.236) -- (3.27,3.636);
\draw[link] (3.27,3.236) -- (3.36,3.236);
\node[txt] at (3.42,3.236) {\parbox[c]{3.550cm}{\raggedright\gfSub Hallucinations \& Wrong Answers}};
\fill[gftrack] (7.2,3.161) rectangle (8.32,3.311);
\fill[gfaccRQ2] (7.2,3.161) rectangle (7.611,3.311);
\node[inner sep=0pt, anchor=east] at (8.75,3.236) {\gfSub 22};
\draw[link] (3.27,3.636) -- (3.36,3.636);
\node[txt] at (3.42,3.636) {\parbox[c]{3.550cm}{\raggedright\gfSub Inconsistent \& Unsuitable Output}};
\fill[gftrack] (7.2,3.561) rectangle (8.32,3.711);
\fill[gfaccRQ2] (7.2,3.561) rectangle (7.424,3.711);
\node[inner sep=0pt, anchor=east] at (8.75,3.636) {\gfSub 12};
\fill[gfaccRQ2] (0,4.172) rectangle (0.62,5.772);
\node[inner sep=0pt, white] at (0.310,4.972) {\gfId G6};
\filldraw[fill=gfaccRQ2!10, draw=gfaccRQ2!65, line width=0.5pt] (0.7,4.172) rectangle (3.05,5.772);
\node[txt] at (0.82,4.972) {\parbox[c]{2.110cm}{\raggedright\gfGroup Efficiency and Benefits}};
\draw[link] (3.05,4.972) -- (3.27,4.972);
\draw[link] (3.27,4.372) -- (3.27,5.572);
\draw[link] (3.27,4.372) -- (3.36,4.372);
\node[txt] at (3.42,4.372) {\parbox[c]{3.550cm}{\raggedright\gfSub Efficiency \& Time Saving}};
\fill[gftrack] (7.2,4.297) rectangle (8.32,4.447);
\fill[gfaccRQ2] (7.2,4.297) rectangle (8.320,4.447);
\node[inner sep=0pt, anchor=east] at (8.75,4.372) {\gfSub 60};
\draw[link] (3.27,4.772) -- (3.36,4.772);
\node[txt] at (3.42,4.772) {\parbox[c]{3.550cm}{\raggedright\gfSub Availability \& Low Barrier}};
\fill[gftrack] (7.2,4.697) rectangle (8.32,4.847);
\fill[gfaccRQ2] (7.2,4.697) rectangle (7.499,4.847);
\node[inner sep=0pt, anchor=east] at (8.75,4.772) {\gfSub 16};
\draw[link] (3.27,5.172) -- (3.36,5.172);
\node[txt] at (3.42,5.172) {\parbox[c]{3.550cm}{\raggedright\gfSub Improved Understanding}};
\fill[gftrack] (7.2,5.097) rectangle (8.32,5.247);
\fill[gfaccRQ2] (7.2,5.097) rectangle (7.424,5.247);
\node[inner sep=0pt, anchor=east] at (8.75,5.172) {\gfSub 12};
\draw[link] (3.27,5.572) -- (3.36,5.572);
\node[txt] at (3.42,5.572) {\parbox[c]{3.550cm}{\raggedright\gfSub Better Results \& Grades}};
\fill[gftrack] (7.2,5.497) rectangle (8.32,5.647);
\fill[gfaccRQ2] (7.2,5.497) rectangle (7.256,5.647);
\node[inner sep=0pt, anchor=east] at (8.75,5.572) {\gfSub 3};
\end{tikzpicture}%
\endgroup
\caption{Groups and sub-groups G4--G6 related to RQ2 (perceived impact).}
\label{fig:groups-2}
\vspace{-0.5em}
\end{figure}

%% file: figures/groups/group_figure_3.tex
\begin{figure}[!b]
\centering
\begingroup
\def\gfSub{\fontfamily{phv}\fontsize{6.1}{7.3}\selectfont}%
\def\gfGroup{\fontfamily{phv}\fontsize{6.4}{7.7}\selectfont\bfseries}%
\def\gfId{\fontfamily{phv}\fontsize{7.4}{8.6}\selectfont\bfseries}%
\hyphenpenalty=10000 \exhyphenpenalty=10000
\definecolor{gfaccRQ1}{HTML}{D0761E}%
\definecolor{gfaccRQ2}{HTML}{2F6CB0}%
\definecolor{gfaccRQ3}{HTML}{3C9A5A}%
\definecolor{gfink}{HTML}{1F1F1F}%
\definecolor{gfmuted}{HTML}{6B6B6B}%
\definecolor{gftrack}{HTML}{EDEDED}%
\begin{tikzpicture}[y=-1cm, gfink, line cap=butt,
  link/.style={draw=gfmuted!80, line width=0.45pt},
  txt/.style={inner sep=0pt, anchor=west}]
\node[anchor=south east, inner sep=0pt, gfmuted] at (8.75,0.21999999999999997) {\gfSub\# answers};
\fill[gfaccRQ2] (0,0.300) rectangle (0.62,3.100);
\node[inner sep=0pt, white] at (0.310,1.700) {\gfId G7};
\filldraw[fill=gfaccRQ2!10, draw=gfaccRQ2!65, line width=0.5pt] (0.7,0.300) rectangle (3.05,3.100);
\node[txt] at (0.82,1.700) {\parbox[c]{2.110cm}{\raggedright\gfGroup Using AI for Learning}};
\draw[link] (3.05,1.700) -- (3.27,1.700);
\draw[link] (3.27,0.500) -- (3.27,2.900);
\draw[link] (3.27,0.500) -- (3.36,0.500);
\node[txt] at (3.42,0.500) {\parbox[c]{3.550cm}{\raggedright\gfSub Explanations \& Understanding}};
\fill[gftrack] (7.2,0.425) rectangle (8.32,0.575);
\fill[gfaccRQ2] (7.2,0.425) rectangle (7.909,0.575);
\node[inner sep=0pt, anchor=east] at (8.75,0.500) {\gfSub 38};
\draw[link] (3.27,0.900) -- (3.36,0.900);
\node[txt] at (3.42,0.900) {\parbox[c]{3.550cm}{\raggedright\gfSub Personalized Learning}};
\fill[gftrack] (7.2,0.825) rectangle (8.32,0.975);
\fill[gfaccRQ2] (7.2,0.825) rectangle (7.723,0.975);
\node[inner sep=0pt, anchor=east] at (8.75,0.900) {\gfSub 28};
\draw[link] (3.27,1.300) -- (3.36,1.300);
\node[txt] at (3.42,1.300) {\parbox[c]{3.550cm}{\raggedright\gfSub Generating Materials}};
\fill[gftrack] (7.2,1.225) rectangle (8.32,1.375);
\fill[gfaccRQ2] (7.2,1.225) rectangle (7.443,1.375);
\node[inner sep=0pt, anchor=east] at (8.75,1.300) {\gfSub 13};
\draw[link] (3.27,1.700) -- (3.36,1.700);
\node[txt] at (3.42,1.700) {\parbox[c]{3.550cm}{\raggedright\gfSub Help When Stuck}};
\fill[gftrack] (7.2,1.625) rectangle (8.32,1.775);
\fill[gfaccRQ2] (7.2,1.625) rectangle (7.405,1.775);
\node[inner sep=0pt, anchor=east] at (8.75,1.700) {\gfSub 11};
\draw[link] (3.27,2.100) -- (3.36,2.100);
\node[txt] at (3.42,2.100) {\parbox[c]{3.550cm}{\raggedright\gfSub Validating Results \& Solutions}};
\fill[gftrack] (7.2,2.025) rectangle (8.32,2.175);
\fill[gfaccRQ2] (7.2,2.025) rectangle (7.405,2.175);
\node[inner sep=0pt, anchor=east] at (8.75,2.100) {\gfSub 11};
\draw[link] (3.27,2.500) -- (3.36,2.500);
\node[txt] at (3.42,2.500) {\parbox[c]{3.550cm}{\raggedright\gfSub Information \& Access to Resources}};
\fill[gftrack] (7.2,2.425) rectangle (8.32,2.575);
\fill[gfaccRQ2] (7.2,2.425) rectangle (7.312,2.575);
\node[inner sep=0pt, anchor=east] at (8.75,2.500) {\gfSub 6};
\draw[link] (3.27,2.900) -- (3.36,2.900);
\node[txt] at (3.42,2.900) {\parbox[c]{3.550cm}{\raggedright\gfSub Automating Routine Tasks}};
\fill[gftrack] (7.2,2.825) rectangle (8.32,2.975);
\fill[gfaccRQ2] (7.2,2.825) rectangle (7.256,2.975);
\node[inner sep=0pt, anchor=east] at (8.75,2.900) {\gfSub 3};
\fill[gfaccRQ2] (0,3.340) rectangle (0.62,5.176);
\node[inner sep=0pt, white] at (0.310,4.258) {\gfId G8};
\filldraw[fill=gfaccRQ2!10, draw=gfaccRQ2!65, line width=0.5pt] (0.7,3.340) rectangle (3.05,5.176);
\node[txt] at (0.82,4.258) {\parbox[c]{2.110cm}{\raggedright\gfGroup Ethics and Social Aspects}};
\draw[link] (3.05,4.258) -- (3.27,4.258);
\draw[link] (3.27,3.619) -- (3.27,4.897);
\draw[link] (3.27,3.619) -- (3.36,3.619);
\node[txt] at (3.42,3.619) {\parbox[c]{3.550cm}{\raggedright\gfSub Reduced Human Interaction \& Help-Seeking}};
\fill[gftrack] (7.2,3.544) rectangle (8.32,3.694);
\fill[gfaccRQ2] (7.2,3.544) rectangle (7.368,3.694);
\node[inner sep=0pt, anchor=east] at (8.75,3.619) {\gfSub 9};
\draw[link] (3.27,4.097) -- (3.36,4.097);
\node[txt] at (3.42,4.097) {\parbox[c]{3.550cm}{\raggedright\gfSub Fairness \& Integrity}};
\fill[gftrack] (7.2,4.022) rectangle (8.32,4.172);
\fill[gfaccRQ2] (7.2,4.022) rectangle (7.293,4.172);
\node[inner sep=0pt, anchor=east] at (8.75,4.097) {\gfSub 5};
\draw[link] (3.27,4.497) -- (3.36,4.497);
\node[txt] at (3.42,4.497) {\parbox[c]{3.550cm}{\raggedright\gfSub Environmental \& Ethical Concerns}};
\fill[gftrack] (7.2,4.422) rectangle (8.32,4.572);
\fill[gfaccRQ2] (7.2,4.422) rectangle (7.237,4.572);
\node[inner sep=0pt, anchor=east] at (8.75,4.497) {\gfSub 2};
\draw[link] (3.27,4.897) -- (3.36,4.897);
\node[txt] at (3.42,4.897) {\parbox[c]{3.550cm}{\raggedright\gfSub Costs}};
\fill[gftrack] (7.2,4.822) rectangle (8.32,4.972);
\fill[gfaccRQ2] (7.2,4.822) rectangle (7.219,4.972);
\node[inner sep=0pt, anchor=east] at (8.75,4.897) {\gfSub 1};
\fill[gfaccRQ3] (0,5.416) rectangle (0.62,6.616);
\node[inner sep=0pt, white] at (0.310,6.016) {\gfId G9};
\filldraw[fill=gfaccRQ3!10, draw=gfaccRQ3!65, line width=0.5pt] (0.7,5.416) rectangle (3.05,6.616);
\node[txt] at (0.82,6.016) {\parbox[c]{2.110cm}{\raggedright\gfGroup Rules and Responsibility}};
\draw[link] (3.05,6.016) -- (3.27,6.016);
\draw[link] (3.27,5.616) -- (3.27,6.416);
\draw[link] (3.27,5.616) -- (3.36,5.616);
\node[txt] at (3.42,5.616) {\parbox[c]{3.550cm}{\raggedright\gfSub Self-Regulated \& Responsible Use}};
\fill[gftrack] (7.2,5.541) rectangle (8.32,5.691);
\fill[gfaccRQ3] (7.2,5.541) rectangle (7.629,5.691);
\node[inner sep=0pt, anchor=east] at (8.75,5.616) {\gfSub 23};
\draw[link] (3.27,6.016) -- (3.36,6.016);
\node[txt] at (3.42,6.016) {\parbox[c]{3.550cm}{\raggedright\gfSub Rules, Guidelines \& Guardrails}};
\fill[gftrack] (7.2,5.941) rectangle (8.32,6.091);
\fill[gfaccRQ3] (7.2,5.941) rectangle (7.405,6.091);
\node[inner sep=0pt, anchor=east] at (8.75,6.016) {\gfSub 11};
\draw[link] (3.27,6.416) -- (3.36,6.416);
\node[txt] at (3.42,6.416) {\parbox[c]{3.550cm}{\raggedright\gfSub Transparency \& Hiding use of AI}};
\fill[gftrack] (7.2,6.341) rectangle (8.32,6.491);
\fill[gfaccRQ3] (7.2,6.341) rectangle (7.275,6.491);
\node[inner sep=0pt, anchor=east] at (8.75,6.416) {\gfSub 4};
\end{tikzpicture}%
\endgroup
\caption{Groups and sub-groups G7--G8 related to RQ2 (perceived impact) and G9 related to RQ3 (usage practices and policies).}
\label{fig:groups-3}
\vspace{-0.5em}
\end{figure}
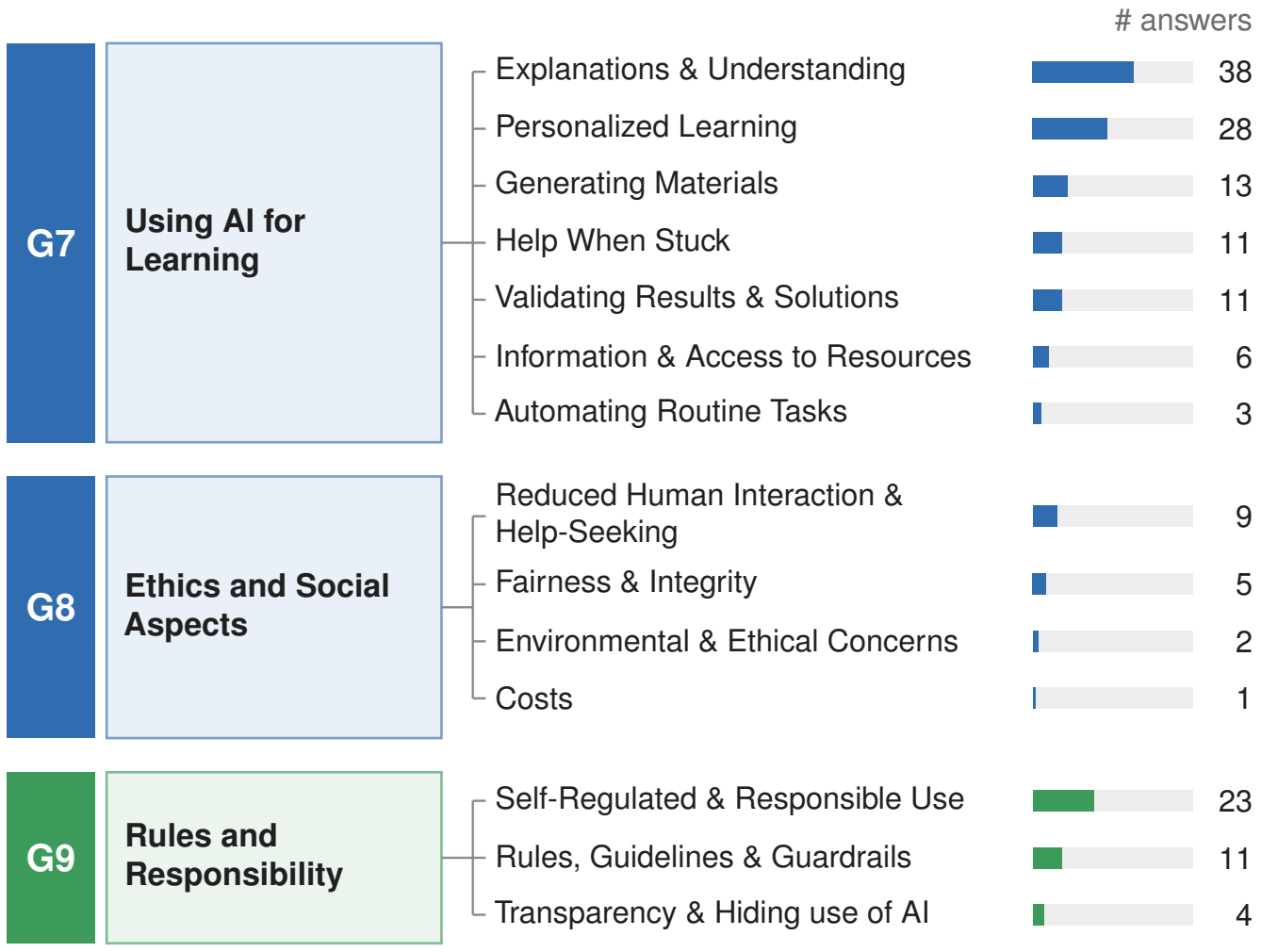

%% file: sec_05_discussion.tex
\section{Discussion}
\label{sec:discussion}
Results from the survey confirm that GenAI is now firmly part of how students work and study, yet the perceived effects are quite diverse. 74\% of students agree with at least one positive and at least one negative impact statement, and two of the largest groups cover both negative effects on learning,  (G4, 80 answers), and AI as a learning aid (G7, 68 answers). 
Beyond these frequently discussed trade-offs between learning support and dependency, several less  obvious themes have emerged. In the following, we  discuss five of them and provide recommendations:
(1)~the perceived pressure to use AI, 
(2)~the gap between how students use it and integration into courses, 
(3)~the quality of AI output and of the teaching material, 
(4)~the loss of human interaction that university is meant to provide, and (5)~unequal access to paid tools.  

 Taken together, these seven recommendations (R1--R7) follow from our findings. Each targets one of the themes above and addresses a gap between how students already use AI and how their courses are designed. They concern \emph{what} we teach (R3, R4), \emph{how} we teach it (R5, R6), and \emph{how} we assess whether students have learned it (R2)  and the \emph{conditions} under which students work with AI (R1, R7)~\cite{denny2024computing,gordon2026taskforce}.


\subsection{``You Have to Use AI'' --  Perceived Pressure}
Although instructors rarely encourage GenAI use, 20 answers expressed pressure to use it regardless (cf. G2). This pressure hence does not come from explicit course requirements, but from the circumstances in which students study.
Reasons here vary, from simple time-related pressure, where students turn to AI during stressful periods or when multiple assignments are due, as one student commented: \emph{``[...] when under time pressure because of assignments, I let my code get checked with an LLM. This probably prevents me from learning [...]. Yet I can't be doing homework for the whole day.''}~\cid{RB-024}. Answers like this suggest that students are well aware of what they lose when they hand work over to AI, yet they do it anyway. 
The same pattern is also visible in the quantitative data: 68\%  of the students agree that AI sometimes keeps them from fully engaging with problem solving, yet 86\% use it at least several times a week. Telling  students about the risks is therefore unlikely to change their behavior as long as the conditions that drive their use stay the same.

A second factor is peer comparison. When students assume that everyone else uses AI, working without it feels like a disadvantage, both in effort and in grades. One student mentioned: \emph{``Sometimes it feels a bit unfair if everyone uses GPTs and you have to spend so much time on these tasks, it's sometimes not rewarding if you don't use these tools''}~\cid{ST-002}, and another stated that this \emph{``discouraged me from putting more effort into learning concepts myself''}~\cid{AS-040}. Taken together, these answers point to a vicious circle. Students use GenAI to cope with their workload, instructors respond to (suspected) AI use with harder or larger tasks, and these tasks make AI use unavoidable. The cycle can develop in courses that neither encourage nor ban AI, possibly because the expectation is never stated.

\begin{recbox}[Not required, but not optional either --\\ The (implicit) expectation to use AI]{Perceived Pressure}
\textbf{R1 -- Make expectations explicit and coordinated.} Use a shared, program-wide scheme of a few levels of AI use, state the level on every assignment, and calibrate workload and difficulty to the chosen level.

\textbf{R2 -- Assess understanding, not only products.} Combine product grading with evidence of individual understanding, so that suspected AI use no longer has to be countered with harder tasks.
\end{recbox}\vspace{.5em}

\noindent R1 and R2 respond to the gap between how much students use GenAI and how little it is coordinated by their courses. Students explicitly ask for clear rules (G9), while current rules, according to the survey,  differ from course to course and instructor to instructor.

In our own courses, we have started to adopt a simple traffic-light scheme with four levels: AI use is \emph{not allowed}, \emph{allowed but must be documented}, \emph{allowed}, or \emph{actively required}. Such schemes trade nuance for clarity, but they are easy to communicate and give students and instructors a shared vocabulary. Similar frameworks are increasingly used in higher education, such as the AI Assessment Scale~\cite{perkins2024artificial,perkins2025reimagining} or the categories of AI use at UCL~\cite{ucl2023categories}. A level alone, however, is not sufficient: Vaidhiyanathan~\cite{vaidhiyanathan2026} observed that under a ``green light'' policy some students still avoided AI out of fear of academic-integrity consequences, which echoes the hidden AI use reported by respondents in our survey. Instructors should therefore explain \emph{why} a level was chosen and how it relates to the learning goals.


\subsection{From Self-Directed Use to Course Integration}
The clearest contrast in our data is between how often students use GenAI (86\% at least several times a week) and how often they are encouraged to do so this often (12\%) as part of their coursework and studies. Policy awareness shows a similar picture. Students therefore need to figure out by themselves how to use AI (responsibly), and their personal rules tend to be relaxed or abandoned under pressure. From the survey responses we can conclude that students do not actually ask for unrestricted use, but for \emph{meaningful} integration, mainly motivated by their future work (G1): \emph{``I would like for our generations to be taught how to use it as a tool, not a replacement of our brains''}~\cid{AS-013}. What is missing is not so much the usage of the tools, but rather the ability to judge their output, i.e., to recognize wrong or unsuitable answers and to tell whether they have actually understood a topic themselves. 
Several students even argued for a staged approach excluding or restricting AI in novice and introductory courses, but then encouraging its use in later, more advanced ones. This, to some extent, contradicts existing strategies where AI is integrated at the very beginning~\cite{vadaparty2024cs1}.
 
Based on the results and our own experience, we, however, cannot decide between these options, but it suggests that the current order is largely accidental and determined by individual instructors rather than by deliberate curriculum design.

\begin{recbox}[The adoption–integration gap --\\ Students have adopted AI; their courses have not (yet)]{Course Integration}
\textbf{R3 -- Teach validating \& judging AI output, not only tool use.} Treat specifying, critiquing, and verifying AI output as explicit learning goals across courses, building on programming foundations rather than replacing them~\cite{cs2023,denny2024computing}.

\textbf{R4 -- Decide the order deliberately.} Whether students practice construction before judgment (foundations-first) or the other way round (AI-first) should be a curriculum-level decision, coordinated across courses, rather than left to individual course policies.
\end{recbox}\vspace{.5em}

\noindent R3 and R4 follow from the finding that students ask for meaningful integration, not unrestricted use (G3). 
Comparing the two potential approaches of foundations-first and AI-first is an important direction for future work. Regardless of the order, programs need to decide which foundations students still have to practice without AI in order to judge AI output, and which content can be reduced or taught differently~\cite{vierhauser2024towards}.


\subsection{Quality on Either Side: AI Output and Teaching Material}
Hallucinations and wrong answers are the most frequent quality concern (G5). Students describe them less as a reason to stop using AI than as a burden: one student felt \emph{``the necessity to always verify answers before submitting a homework assignment''}~\cid{ST-041} and another noted that hallucinations are hard to spot \emph{``especially when a subject is new to me''}~\cid{RB-032}. This reflects the situation of students learning a new topic. Checking AI output thus requires the understanding that students are still trying to build, which is why judging AI output is important, and further reinforces R3. Even correct output can be unsuitable, as AI \emph{``often uses information/techniques that are not provided in the course material''}~\cid{RB-015}. 

Interestingly, one student raised the same concern about their instructors, observing that \emph{``profs use AI and the materials quality reduces''}~\cid{RB-040}.

\begin{recbox}[AI Slop goes both ways.]{Quality}
\textbf{R5 -- Hold AI-generated teaching material to the same standard.}
Review AI-generated slides, exercises, and solutions like any other course
material, and make AI use in teaching as transparent as students are asked to
make theirs.
\end{recbox}\vspace{.5em}

\noindent R5 reflects that quality concerns go beyond AI output. Instructors increasingly use GenAI to create exercises, explanations, and feedback. Students ask for clear rules on their own AI use. The same transparency should also be applied to teaching material, which would  make these rules for students even more credible. Errors in material remain errors, regardless of who produced them.


\subsection{Losing the Purpose of University Education: Social Interactions}
Some of the benefits students value most about GenAI are related to its constant availability and (partial) replacement of asking another person. Several comments referred to the \emph{``not judgy and always available tutor''}~\cid{RB-010}, \emph{``Being able to get an answer to any question''}~\cid{ST-049}, or \emph{``Asking dumb questions [...]''}~\cid{ST-041, RB-021}.
However, the same benefit is also perceived as a significant downside.
Students report interacting less frequently with both lecturers and peers, asking ChatGPT instead of a professor, or generating homework assignments instead of joining a study group with other students.  
This not only affects the learning outcome negatively, but also the social aspects of university life.  One student, who received wrong explanations from AI in some subjects, admitted: \emph{``I didn't ask my professor or tutors for help [...] because in a world full of tools, why burden a human?''}~\cid{RB-010}. 
Interestingly, the line between a perceived benefit and risk is somewhat blurred, as students also describe not needing teachers or peers as a positive change when asked about their study habits (\emph{``no need to annoy other people or profs with my questions''}~\cid{ST-040}).

From an educator's perspective, this can also have a significant impact on assessing the progress, and effectiveness of a lecture. If AI answers the questions students would otherwise ask, instructors lose an important source of feedback on what students have not
understood.

\noindent R6 addresses the most frequent social concern mentioned, reduced interaction with peers and lecturers (G8). 
This appears to be further connected to the reduced effort mentioned (G4), when answers are always available, students skip the hard parts of learning and understanding. 
Course-aware tutors that provide hints rather than solutions~\cite{Kazemitabaar2024}, can also build this effort back in. 

\begin{recbox}[Why burden a human? --\\ The AI chatbot replaces chatting with fellow students and educators]{Human Interaction}
\textbf{R6 -- Scaffold effort and foster interaction rather than letting AI replace them.}
Make class time a place for engaging, hands-on activities, e.g., live coding with students, short tasks that students attempt on their own and then discuss in pairs, and peer code review. Offer low-threshold, anonymous channels for questions, so that asking a human is no harder than asking a chatbot. When AI support is offered, prefer course tutors that give hints rather than solutions and let instructors see questions students ask.

\end{recbox}
\vspace{.5em}

\subsection{Equity of Access: ``Pay to Win''?} 
Access to capable models is mostly self-organized and self-financed: 45\% of the students use only free versions, 34\% pay for subscriptions themselves (typically 8--25~EUR per month), and only 8\% receive access from their university. This matters because students' experiences appear to differ with the tools they can afford. Since students use GenAI whether or not a course allows it, grades may partly reflect access to tools rather than ability alone. In online games, this is known as \emph{pay to win}: players buy advantages that affect the outcome, which others often perceive as unfair or even as cheating~\cite{freeman2022paytowin}. In courses that implicitly expect AI use, a subscription can similarly become an advantage that only some students can buy.

\vspace{1em}
\begin{recbox}[When AI is expected, a subscription becomes part of the grade.]{Equity of Access}
\textbf{R7 -- Ensure equal access.} Provide all students with access to capable AI tools, independent of individual course requirements, and design tasks that require AI around the tools that are actually provided.
\end{recbox}\vspace{.5em}

\noindent R7 is based on two observations. First, access is largely self-financed, and only few students receive tools through the university. Second, students link the quality of their results to what they can afford, which is in line with prior work comparing free and paid model versions~\cite{mcgee2024equity}. 

%% file: sec_06_threats.tex
\section{Threats to Validity}
\label{sec:threats}
As with any survey study, our results are subject to several threats to validity~\cite{runeson2009guidelines}. 

\textbf{Internal Validity:} Since participation was voluntary, students with strong opinions on GenAI or frequent users may have been more likely to participate, and only 66 students answered at least one open question. However, the answers range from very positive to rejecting AI, and agreement with the negative impact statements is substantial. As we distributed the survey partly in our own courses, students might also have answered in a socially desirable way. To mitigate this, the survey was anonymous, students were informed about this beforehand, and participation had no effect on grades and was not compensated.

\textbf{External Validity:} Our sample consists of 96 students at two universities, mostly in the early or middle phase of a CS or BI bachelor's program, and 78\% male. The focus on early-stage students was intended, as foundational skills are developed in this phase. Since the survey did not ask for the institution, we cannot compare the two universities. Our results thus cannot be fully generalized to all programming and SE students or to other disciplines. Moreover, the survey covers a single term (summer 2026), and usage and perceptions may change quickly as GenAI tools and policies evolve. Nevertheless, several findings, such as the trade-off between learning support and over-reliance, or hallucinations, were also observed in previous surveys~\cite{yabaku2024,luciano2025}, suggesting that they are not specific to our institutions.

\textbf{Construct Validity:} Our results rely on self-reports, which may differ from actual behavior. In particular, ``always validating or rewriting'' AI output may be over-reported as the desirable answer; we therefore treat these numbers as an upper bound, consistent with the gaps in understanding students describe. To avoid steering answers, we balanced positive and negative impact statements and asked neutrally for both risks and benefits.

\textbf{Reliability:}
To reduce the influence of individual researchers, three researchers coded all answers independently and made all grouping decisions jointly until reaching consensus (cf.~\citesec{method}). Claude Code was only used to create analysis scripts; all coding and grouping was done manually, and all script results were checked by at least one researcher. The survey, anonymized responses, and codes are available in our replication package.

%% file: sec_07_conclusion.tex
\section{Conclusion}
\label{sec:conclusion}
In this paper, we presented a mixed-methods survey on how CS and BI students at two universities use GenAI in their studies, how they perceive its impact on their learning, and how they handle AI-generated output and institutional policies. 
Our results indicate that GenAI has become part of everyday studies, but that adoption is largely self-directed rather than as part of students' courses. Students perceive GenAI both as a learning aid and a risk: they value it as an always-available, personalized tutor, but describe how it lets them skip the effortful part of learning, which they often only notice in exams. Lacking clear and consistent rules, students largely rely on personal strategies for responsible use, which they relax under time pressure and when they feel they must keep up with their peers. Further concerns include the loss of interaction with peers and lecturers and unequal access to paid tools. Our seven recommendations address these issues at course, assessment, and curriculum level. Future work should complement self-reports with objective learning measures and compare foundations-first and AI-first course sequences.

\section{Data Availability}

 Our replication package includes the questionnaire, the anonymized responses, all coding rounds, and is available at \url{https://github.com/TeachingAndLearningSciences/aiuseagesurvey}.\vspace{0.75em}